\documentclass[prd]{revtex4}
\usepackage{float}
\usepackage{graphicx}
\usepackage{caption}
\usepackage{amsmath}
\usepackage{array}
\usepackage{bm}
\usepackage{amssymb}
\usepackage{amsfonts}
\usepackage{color}

\newcommand{\dd}{\mathrm{d}}

\newcommand{\mS}{m_\sigma}
\newcommand{\gs}{g_s}
\newcommand{\vq}{\bm q}
\newcommand{\vk}{\bm k}
\newcommand{\Eq}{E_q}

\newcommand{\Sig}{\overline{\Sigma}}
\newcommand{\eps}{\epsilon}
\newcommand{\AX}{\mathcal A}

\newcommand{\GeV}{\mathrm{GeV}}
\newcommand{\fm}{\mathrm{fm}}
\newcommand{\sgn}{\operatorname{sgn}}
\newcommand{\on}{\big|_{q_0=E_q}}

\begin{document}
\title{Quark spin polarization from thermodynamic gradients near the QCD critical end point}
\author{Ziyue Wang}
\affiliation{Department of Physics, Shanghai Normal University, Shanghai 200234, China}
\date{\today}
\begin{abstract}
We study how critical scalar fluctuations modify the polarization of
massive quarks in response to thermodynamic gradients near the QCD
critical end point within a quantum kinetic framework. We isolate the spin polarizing source generated by the spacetime gradient of the quark vector self-energy arising from coupling to scalar fluctuations. As the correlation length increases, the thermodynamic derivatives of the leading infrared self-energy can become singular. Three-dimensional Ising scaling gives response coefficients that grow approximately as \(\xi^{0.59}\) and \(\xi^{1.5}\) along the temperature-like and magnetic-field-like directions, respectively.  Illustrative estimates show that the selected contribution can become comparable in magnitude to the conventional local equilibrium chemical potential gradient contribution, particularly at lower quark momenta. 
\end{abstract}
\maketitle

\section{Introduction}
\label{sec:intro}
Spin observables in relativistic heavy ion collisions provide access to the rotational motion and microscopic interactions of strongly interacting matter. Measurements of global and local hyperon polarization \cite{STAR:2017ckg,STAR:2018GlobalPolarization,STAR:2019LocalPolarization,ALICE:2019GlobalPolarization,STAR:2021GlobalPolarization} and vector meson spin alignment \cite{STAR:2008SpinAlignment,ALICE:2019SpinAlignment,STAR:2022fan} have motivated the study of how the medium generates and transports spin. A related question is how this response changes near a possible critical end point of quantum chromodynamics (QCD), where long wavelength fluctuations become increasingly important. Singh et al. have found that the critical behavior of the equation of state can suppress the thermal vorticity contribution to \(\Lambda\) polarization near midrapidity~\cite{SinghAlam:2023Critical}.
Chen et al.\ studied how the QCD phase transition affects quark spin fluctuations and quark-antiquark spin correlations~\cite{ChenEtAl:2025CriticalSpin}.
Here we ask how critical fluctuations modify the response of a single quark to a given thermodynamic gradient through its self-energy.
Related examples also occur in condensed matter.
Superconducting fluctuations can modify the spin Hall effect~\cite{WatanabeEtAl:2022Fluctuation}, and soft optical phonons can affect spin transport near a ferroelectric quantum critical point~\cite{KimChung:2024Phonon}.

Quantum kinetic theory provides a microscopic framework for spin transport beyond thermal equilibrium. Chiral kinetic theory was developed for massless fermions using both semiclassical and covariant Wigner function approaches \cite{Stephanov:2012ki,SonYamamoto:2012CKT,ChenEtAl:2012CKT,HidakaPuYang:2016CKT}.
The Wigner function formalism was subsequently extended to massive fermions \cite{GaoLiang:2019Spin,WeickgenanntEtAl:2019Spin,Hattori:2019ahi,WangEtAl:2019Spin}, with later work incorporating collision terms \cite{Yang:2020hri,WeickgenanntEtAl:2020Collisions,ShengEtAl:2021Collisions}.
Quantum kinetic descriptions of spin transport in QED and QCD plasmas have also been developed~\cite{Lin:2021QED,Lin:2026QCD}. These methods have been extensively applied to the study of spin polarization induced by hydrodynamic gradients \cite{LiuYin:2021Gradients,FuEtAl:2021Shear,YiEtAl:2021Local,WuEtAl:2022BES,YiEtAl:2023Helicity}, and also spin Hall effect~\cite{LiuYin:2021SpinHall, Fu:2022myl}. They have also been employed to investigate vector meson spin alignment induced by shear stress \cite{WagnerEtAl:2022Tensor}, glasma fields \cite{KumarEtAl:2023Alignment}, and fluctuations of strong interaction fields \cite{ShengEtAl:2023Alignment,ShengEtAl:2024Dynamics,ShengEtAl:2023Momentum}.
Collisions can also modify spin polarization~\cite{FangEtAl:2022QED}, including the response to shear~\cite{LinWang:2022Shear,FangPu:2025Collisions} and to gradients of the thermal chemical potential~\cite{FangPu:2025Collisions}.
While these collision terms are associated with the imaginary part of the retarded self-energy, its real part gives rise to dispersive corrections that can also affect spin polarization. 
Fang et al.~\cite{Fang:2023bbw} incorporated these dispersive corrections into quantum kinetic theory. They showed that the antisymmetric gradient of the real vector self-energy enters the axial Wigner function in the same combination as the electromagnetic field strength. This observation suggests that the spin response can be sensitive to a rapidly varying
self-energy even when its magnitude is small.

Building on this framework, we calculate the vector self-energy generated by soft sigma fluctuations and examine how its spacetime variation modifies this source near the QCD critical end point. Near the critical point, fluctuations of the chiral condensate become long ranged~\cite{StephanovRajagopalShuryak:1998CEP,StephanovRajagopalShuryak:1999Freezeout}.
We use an effective scalar field to describe these fluctuations. If hadronization occurs near the critical region on the freeze-out hypersurface \cite{StephanovRajagopalShuryak:1999Freezeout}, interactions between quarks and chiral fluctuations may influence the spin polarization of hadrons. To describe this interaction, we employ the quark-meson model, in which quarks couple to fluctuations of the sigma field through a Yukawa interaction. We evaluate the one loop quark self-energy and derive its contribution to the spin polarization using quantum kinetic theory. Particular attention is paid to soft sigma fluctuations, which are most sensitive to the growing correlation length. Although their contribution to the self-energy remains finite, its response to thermodynamic gradients can become enhanced near the CEP. We examine this enhancement along the temperature-like and magnetic-field-like directions of the Ising description \cite{ParottoEtAl:2018Ising}. Our illustrative estimates show a stronger enhancement along the magnetic-field-like direction, particularly at lower quark momenta, where the correction can become appreciable relative to the conventional chemical potential gradient contribution. 

We derive the kinetic source in Sec.~\ref{sec:kinetic} and calculate the infrared contribution to the self-energy in Sec.~\ref{sec:loop}. We obtain the critical response in Sec.~\ref{sec:scaling}, estimate its size in Sec.~\ref{sec:estimates}, and conclude in Sec.~\ref{sec:outlook}. Appendix~\ref{app:soft} gives the details of the soft-momentum expansion and the evaluation of the infrared integrals.

\section{Spin polarization induced by self-energy gradients}
\label{sec:kinetic}
In the notation of Ref.~\cite{Fang:2023bbw}, the dispersive self-energy is \(\Sig=\Sigma^\delta+\operatorname{Re}\Sigma^r\), where \(\Sigma^\delta\) denotes a local mean field and $\Sigma^r$ being the retarded one-loop self-energy. Its vector and scalar components define \(\widetilde q_\mu=q_\mu+\Sig_{V,\mu}\) and \(\widetilde M=M-\Sig_F\). The axial Wigner
function of Eq.~(95) of Ref.~\cite{Fang:2023bbw} reads
\begin{align}
\mathcal{A}_{\mu}^{<}(q,X)
={}&2\pi\epsilon(q_0)
\Big\{
\delta(\widetilde q^{\,2}-\widetilde M^{\,2})
\left[
a_\mu f_A^{<}
+\hbar S_{n,\mu\nu}(\widetilde q,\widetilde m)
\widetilde{\mathcal D}^{\nu}f_V^{<}
-\overline{\Sigma}_{A,\mu}f_V^{<}
\right]
\nonumber\\
&
-\delta'(\widetilde q^{\,2}-\widetilde M^{\,2})f_V^{<}
\Big[
\frac{\hbar}{2}\epsilon_{\mu\nu\alpha\beta}
\widetilde q^{\,\nu}
\left(
QeF^{\alpha\beta}
+2\nabla^{[\alpha}\overline{\Sigma}_V^{\beta]}
\right)
+\widetilde m\,\epsilon_{\mu\nu\alpha\beta}
\widetilde q^{\,\nu}\overline{\Sigma}_T^{\alpha\beta}
+2(\overline{\Sigma}_A\cdot\widetilde q)\widetilde q_\mu
-2\widetilde m^{\,2}\overline{\Sigma}_{A,\mu}
\Big]
\Big\}.
 \label{eq:wigner}
\end{align}
Here \(a_\mu f_A^<\) is the dynamical spin density, \(f_V^<\) is the vector distribution, \(S_n^{\mu\nu}\) is the spin tensor in frame \(n^\mu\), and \(\widetilde{\mathcal D}^\nu\) is the interaction corrected phase space derivative. The subscripts \(A\) and \(T\) on \(\Sig\) denote the axial and tensor components. The prime on a delta function denotes differentiation with respect to its argument. Of particular interest here is $2\nabla^{[\alpha}\overline{\Sigma}_V^{\beta]}$, which appears alongside the electromagnetic field strength and therefore provides an additional spin polarization source even when $F^{\alpha\beta}=0$. 

We set \(F^{\alpha\beta}=0\) and isolate the explicit gradient of the one-loop vector self-energy. Defining \(H_{\alpha\beta}=\partial_{X,\alpha}\operatorname{Re}\Sigma^r_{V,\beta}\), we obtain
\begin{equation}
 \delta\AX^{<,\mu}_{\Sigma}
 =-2\pi\hbar\,\sgn(q_0)\,\delta'(q^2-M^2)\,
  f_V^<\,\eps^{\mu\nu\alpha\beta}q_\nu H_{\alpha\beta}.
 \label{eq:source}
\end{equation}
For a Yukawa coupling \(\gs\), \(H_{\alpha\beta}\) already carries one gradient and two powers of \(\gs\). Replacing \(q\) and \(M\) by their loop shifted values within Eq.~\eqref{eq:source} would first change it at order \(\hbar\gs^4\partial_X\). Other terms in Eq.~\eqref{eq:wigner} can contribute at order \(\hbar\gs^2\partial_X\). For example, the spin term already contains \(\partial_X^\nu f_V^<\) at tree level. The one-loop shift of the momentum in the spin tensor therefore generates a term
\(\hbar\,\delta S_{n,\mu\nu}\,\partial_X^\nu f_V^<\) with \(\delta S_{n,\mu\nu}=O(\gs^2)\).
Here we focus on only the explicit self-energy gradient term in Eq.~\eqref{eq:source}.

For a fluid element with four-velocity \(u^\mu\), write \(q^\mu=q_0u^\mu+q_\perp^\mu\). In the local rest frame, introduce $E_{q}=\sqrt{M^2+\mathbf q^2}$ and $f\equiv  f_V^< $, the positive energy current at fixed \(\vq\) is
\begin{equation}
 \delta J_{5,\Sigma}^\mu(\vq,X)
 =\int_0^\infty\frac{\dd q_0}{2\pi}\,\delta\AX^{<,\mu}_\Sigma
 =-\hbar\eps^{\mu\nu\alpha\beta}\int_0^\infty\!\dd q_0\,
  \delta'(q_0^2-\Eq^2)\,q_\nu f H_{\alpha\beta}.
 \label{eq:current-int}
\end{equation}
For a function \(L\) smooth near the pole, integration over $q_0$ by parts gives $ \int_0^\infty\!\dd q_0\,\delta'(q_0^2-\Eq^2)L(q_0)=-\frac{1}{4\Eq^2}(L'(\Eq)-L(\Eq)/\Eq)$. 
Applying this identity to \(q_\nu fH_{\alpha\beta}\), we hence obtain
\begin{equation}
 \delta J_{5,\Sigma}^\mu
 =\frac{\hbar}{4\Eq^2}\eps^{\mu\nu\alpha\beta}
 \left[\bar q_\nu\big(f' H_{\alpha\beta}+f\,\partial_{q_0}H_{\alpha\beta}\big)
 -\frac{q_{\perp,\nu}}{\Eq}fH_{\alpha\beta}\right]_{q_0=\Eq}.
 \label{eq:current-general}
\end{equation}
where $\bar q^\mu\equiv E_{\mathbf q} u^\mu+q_\perp^\mu$ is defined as the positive energy on-shell momentum. Here and below \(f'=\partial_{q_0}f\) at fixed spatial
momentum. In this case, the required loop information consists of the on-shell vector component self-energy $\operatorname{Re}\Sigma_{V,\beta}(q,X)|_{q_0=E_{\mathbf q}}$  and the on-shell vector component self-energy derivative $\partial_{q_0}\operatorname{Re}\Sigma_{V,\beta}(q,X)|_{q_0=E_{\mathbf q}}$.

We isolate the variation of the scalar correlation length at fixed
probe mass and fluid velocity. In this partial response the pole
position \(\Eq\) is independent of \(\mS\). Differentiation with respect to
\(\mS\) thus commutes with evaluation at \(q_0=\Eq\).
We take the energy derivative before imposing the on-shell condition.

\section{Infrared contribution to the quark self-energy}
\label{sec:loop}
\subsection{One-loop vector self-energy}
We describe the strange quark by a field \(\psi_s\) of fixed mass \(M\)
and the scalar fluctuation about the local mean field by \(\varphi\).
The effective Lagrangian is
\begin{equation}
 \mathcal L=\bar\psi_s(i\gamma^\mu\partial_\mu-M)\psi_s
 +\tfrac12(\partial_\mu\varphi)^2-\tfrac12\mS^2\varphi^2
 -\gs\varphi\bar\psi_s\psi_s+\mathcal L_{\rm int}[\varphi].
 \label{eq:model}
\end{equation}
The coupling \(\gs\equiv g_{s\sigma_{\rm crit}}\) measures the overlap of the scalar fluctuation with the strange condensate. For example, in the nonstrange-strange basis of a three flavor quark meson model \cite{Schaefer:2008hk}, the scalar Yukawa interaction is $ \mathcal L_Y^{\rm scalar}=-\frac{g}{2}\delta\sigma_x(\bar u u+\bar d d)-\frac{g}{\sqrt{2}}\delta\sigma_y\bar s s$. For a normalized scalar direction \(\varphi=\cos\theta_s\,\delta\sigma_x+\sin\theta_s\,\delta\sigma_y\), projection onto this direction gives $\gs=\frac{g}{\sqrt{2}}\sin\theta_s$. The angle parametrizes the strange admixture. Its value at the CEP would require a separate calculation of the scalar mixing matrix.

For the loop we consider critical fluctuation mediated by a scalar sigma meson which has a narrow pole, with
\begin{equation}
 \omega_k^2=k^2+\mS^2,\qquad k=|\vk|,\qquad \mS(X)=\xi^{-1}(X).
 \label{eq:mass}
\end{equation}
The relation \(\mS=\xi^{-1}\) fixes the static screening mass.
Identifying it with the mass of a narrow pole in Eq.~\eqref{eq:mass} is an additional dynamical assumption.
The retarded self-energy is defined as
\begin{equation}
\Sigma^r_\sigma(q,X)=i\Sigma^{++}_\sigma(q,X) - i\Sigma^>_\sigma(q,X).
 \label{eq:Sigma_r_sigma_def}
\end{equation}
Since $\Sigma^{\gtrless}_\sigma$ are real, the real part of the retarded self-energy is obtained from the imaginary part of the time-ordered self-energy, $\mathrm{Re}\,\Sigma^r_\sigma(q,X) =-\mathrm{Im}\,\Sigma^{++}_\sigma(q,X)$. After the Wigner transform and keeping only the leading term in the gradient expansion, the time-ordered vector self-energy is
\begin{equation}
 \Sigma^{++}_{V,\beta}(q,X)
 =\tfrac14\operatorname{tr}[\gamma_\beta\Sigma^{++}(q,X)]
 =\gs^2\int\frac{\dd^4k}{(2\pi)^4}\,
 V^{++}_\beta(q-k,X)D^{++}_\sigma(k,X).
 \label{eq:loop}
\end{equation}
The external distribution \(f_V^<\) in Eq.~\eqref{eq:source} can be kept general until the comparison with local equilibrium. In the fluid rest frame, \(\vq\) is the only spatial direction available after integrating over \(\vk\). Rotational symmetry therefore fixes the form of the vector self-energy,
\begin{equation}
 \operatorname{Re}\Sigma^r_{V,\beta}(q,X)
 =A(q,X)u_\beta+B(q,X)q_{\perp,\beta}.
 \label{eq:decomp}
\end{equation}
In general, the spacetime derivative of the vector self-energy acts on both the scalar coefficients $A$ and $B$ and the basis vectors $u_\beta$ and $q_{\perp,\beta}$. In the present work, we focus on the leading critical contribution induced by thermodynamic gradients. As will be shown below, the leading infrared contributions to the onshell self-energy and its derivative are linear in $m_\sigma=\xi^{-1}$. Consequently, contributions involving velocity gradients are proportional to $m_\sigma\partial_\alpha u_\beta$ and vanish in the critical limit, provided that the velocity gradients remain finite. In contrast, derivatives acting on $m_\sigma$ generate terms proportional to $\partial_\alpha m_\sigma$, which can be critically enhanced owing to the singular thermodynamic derivatives of the inverse correlation length. We therefore evaluate the spacetime derivative at fixed four momentum and fluid velocity, obtaining
\begin{equation}
 H_{\alpha\beta}
 =u_\beta\partial_\alpha A
 +q_{\perp,\beta}\partial_\alpha B.
\end{equation}
Substituting this expression into Eq. \eqref{eq:current-general}, we obtain
\begin{equation}
 \delta J_{5,\Sigma}^\mu
 =\frac{\hbar}{4\Eq^2}\eps^{\mu\nu\alpha\beta}q_{\perp,\nu}u_\beta\Big[f'_q(\partial_\alpha A_\sigma-E_q\partial_\alpha B_\sigma)+f_q\partial_\alpha C_{\sigma,\partial}-\frac{f_q}{E_q}\partial_\alpha A_\sigma\Big].
 \label{eq:current-decompose}
\end{equation}
The three quantities we need are defined as 
\begin{equation}
 A_\sigma\equiv A\on,\qquad B_\sigma \equiv B\on,\qquad
 C_{\sigma,\partial}\equiv \left[\partial_{q_0}A-\Eq\partial_{q_0}B\right]_{q_0=\Eq}.
 \label{eq:abc}
\end{equation}

Now we move on to explicitly evaluate the above introduced A, B and C. At leading order, the time-ordered vector quark propagator is the vacuum propagator plus the thermal on-shell correction, \(V^{++}_\alpha\) is the vector component of the time-ordered quark propagator. While $D^{++}_\sigma$ is time-ordered sigma propagator, 
\begin{align}
V^{++}_\beta(\ell,X)&=\frac{i \ell_{\beta}}{\ell^2-M^2+i0^+} -  2\pi \ell_{\beta}\delta(\ell^2-M^2) \tilde n_F(\ell,X),\nonumber\\
D^{++}_\sigma(k,X)&=\frac{i}{k^2-m_\sigma^2+i0^+}+ 2\pi \delta(k^2-m_\sigma^2) n_B(k_0,X).
\end{align}
where $\tilde n_F(\ell,X)=\theta(\ell_{0})n_F^+(E,X)+\theta(-\ell_{0})n_F^-(E,X)$, with $n_F^\pm(E,X) = \frac{1}{e^{\beta(X)(E\mp\mu(X))}+1}$ and $E=\sqrt{\ell^2+m^2}$. $n_B(k_0,X)=\frac{1}{e^{\beta(X)|k_0|}-1}$ is the Bose distribution function. 

Substituting the time-ordered propagator into \eqref{eq:loop}, after integration over $k_{0}$ we have 
\begin{align}
\mathrm{Re}\,\Sigma^r_{\sigma,V,\alpha}(q,X)
&=g_s^2\int\frac{d^3k}{(2\pi)^3} \frac{1} {4E_{\mathbf q-\mathbf k}\omega_{\sigma,\mathbf k}}
\mathcal I_\alpha(q,k;X),
\label{eq:ReSigma_sigma_k}
\end{align}
with
\begin{align}
\mathcal I_\alpha(q,k;X)
&=q_{1,\alpha}^{(+)}P_+ F_+
+q_{1,\alpha}^{(-)}P_-F_-
-(q_\alpha-k_\alpha^{(+)})R_+  N_B
-(q_\alpha-k_\alpha^{(-)})R_-N_B.
\label{eq:Ialpha_sigma_explicit}
\end{align}
where $q_{1}^{(\pm)\mu}=\big(\pm E_{\mathbf q-\mathbf k},\,\mathbf q-\mathbf k\big)$, 
$k^{(\pm)\mu}=\big(\pm\omega_{\sigma,\mathbf k},\,\mathbf k\big)$ and  $E_{\mathbf q-\mathbf k}=\sqrt{M^2+(\mathbf q-\mathbf k)^2}$, $\omega_{\sigma k}=\sqrt{\mathbf k^2+m_\sigma^2}$. For convenience, define $F_\pm\equiv n_F^\pm(E_{\mathbf q-\mathbf k})-\frac12$ and $N_B\equiv n_B(\omega_{\sigma,\mathbf k})+\frac12$. And we have introduced denominator combinations
\begin{align}
P_\pm(q_0)
&=
\frac{1}{q_0\mp E_{\mathbf q-\mathbf k}-\omega_{\sigma,\mathbf k}}
-\frac{1}{q_0\mp E_{\mathbf q-\mathbf k}+\omega_{\sigma,\mathbf k}},\nonumber\\
R_\pm(q_0)
&=
\frac{1}{q_0-E_{\mathbf q-\mathbf k}\mp\omega_{\sigma,\mathbf k}}
-\frac{1}{q_0+E_{\mathbf q-\mathbf k}\mp\omega_{\sigma,\mathbf k}},
\label{eq:pole-pairs}
\end{align}
$\mathcal I_\alpha(q,k;X)$ can be divided into 
\begin{align}
\mathcal I_\alpha(q,k;X)&=u_\alpha \mathcal J_u(q,k;X)+(q_{\perp,\alpha}-k_{\perp,\alpha})\mathcal J_\perp(q,k;X),\nonumber\\
\mathcal J_u&=E_{\mathbf q-\mathbf k}\left(F_+P_+-F_-P_-\right)-N_B((q_0-\omega)R_++(q_0+\omega)R_-),\nonumber\\
\mathcal J_\perp&=F_+P_++F_-P_--N_B(R_++R_-).
\end{align}
Let \(x=\cos\theta=\widehat{\mathbf q}\cdot\widehat{\mathbf k}\).
The azimuthal average of \(\mathbf q-\mathbf k\) about \(\mathbf q\)
is \((1-kx/|\mathbf q|)\mathbf q\). Projecting the loop onto
\(u_\alpha\) and \(q_{\perp,\alpha}\) therefore gives
\begin{align}
 A_\sigma
 &=g_s^2\int_{\mathbf k}
 \frac{\mathcal J_u|_{q_0=E_q}}{4E_{\mathbf q-\mathbf k}\omega_k},
 \nonumber\\
 B_\sigma
 &=g_s^2\int_{\mathbf k}
 \frac{1}{4E_{\mathbf q-\mathbf k}\omega_k}
 \left(1-\frac{kx}{|\mathbf q|}\right)
 \mathcal J_\perp\big|_{q_0=E_q},
 \nonumber\\
 C_{\sigma,\partial}
 &=g_s^2\int_{\mathbf k}
 \frac{1}{4E_{\mathbf q-\mathbf k}\omega_k}
 \left[
 \partial_{q_0}\mathcal J_u
 -E_q\left(1-\frac{kx}{|\mathbf q|}\right)
 \partial_{q_0}\mathcal J_\perp
 \right]_{q_0=E_q}.
 \label{eq:she-ir-projections}
\end{align}
Here \(\int_{\mathbf k}\equiv\int d^3k/(2\pi)^3\).
The energy derivative is taken at fixed spatial momentum and medium
parameters before setting \(q_0=E_q\). In particular, the factor
\(E_q\) multiplying \(\partial_{q_0}\mathcal J_\perp\) is held fixed.

\subsection{Leading infrared behavior}

For the critical contribution, we take the soft sigma limit. Near the CEP, the leading dependence of the loop on the correlation length comes from soft scalar modes with momenta
\begin{equation}
 |\mathbf k| \sim m_\sigma \sim \xi^{-1}.
\end{equation}
This is not saying that every sigma mode has momentum of order $m_\sigma$. It means the critical part of the loop integral is dominated by the infrared sigma modes whose momentum is comparable to the sigma screening mass. The modes with $|\vec{k}|<m_\sigma$ are strongly affected by criticality. Modes with $|\vec{k}|\gg m_\sigma$ do exist, but they are less sensitive to the growing $\xi$. In this soft region, \(k^2\) and \(m_\sigma^2\) are comparable. An expansion in \(m_\sigma^2/k^2\) at fixed \(k\) would miss the term linear in \(m_\sigma\) that arises after momentum integration.

We introduce a separation scale \(m_\sigma\ll\Lambda\ll\min(E_q,T)\) and restrict \(\int_{\mathbf k}\) in this subsection to \(k<\Lambda\).
At fixed \(v=|\mathbf q|/E_q<1\), the integrand for \(k>\Lambda\) admits a Taylor series in \(m_\sigma^2\) near zero.
In the soft region we scale \(k\) and \(m_\sigma\) together, keeping their ratio arbitrary. Under \((k,m_\sigma)\to\lambda(k,m_\sigma)\), the measure \(d^3k\) scales as \(\lambda^3\). We therefore expand the integrands of Eq.~\eqref{eq:she-ir-projections}, including the factor \(1/(4E_{\mathbf q-\mathbf k}\omega_k)\), through order \(\lambda^{-2}\). 
The expansions needed for the quark energy and the occupation factors are
$E_{\mathbf q-\mathbf k}=E_q-vkx+O(k^2/E_q)$, $F_+=F_q+O(k/T)$, $N_B=\frac{T}{\omega_k}+O(\omega_k/T)$, where \(F_q\equiv n_F^+(E_q)-1/2\) refers to the internal quark
in the loop. We keep \(\omega_k=\sqrt{k^2+m_\sigma^2}\) unexpanded. 
Appendix~\ref{app:soft} gives the expansion for all three projections. We find
\begin{align}
 A_\sigma^{\mathrm{soft}}
 &\simeq -\frac{g_s^2 F_q}{2}I_0
 -\frac{g_s^2T}{4E_q}\left(2I_0-m_\sigma^2 I_2\right),
 \nonumber\\
 B_\sigma^{\mathrm{soft}}
 &\simeq -\frac{g_s^2 F_q}{2E_q}I_0
 -\frac{g_s^2T}{4E_q^2}\left(2I_1-m_\sigma^2 I_2\right), \nonumber\\
  C_{\sigma,\partial}^{\mathrm{soft}}
& \simeq -\frac{g_s^2 F_q}{2E_q}\frac{1-v^2}{v}\,\partial_v I_0
 +\frac{g_s^2T}{4E_q^2}
 \left(1-\frac{1-v^2}{v}\,\partial_v\right)
 \left(2I_0-m_\sigma^2 I_2\right).
 \label{eq:she-ir-ABC}
\end{align}
We introduce \(\partial_v\) only after taking the energy
derivative in Eq.~\eqref{eq:she-ir-projections}. In Eq.~\eqref{eq:she-ir-ABC}
it acts only on the integrals at fixed \(m_\sigma\) and \(\Lambda\).
The remaining momentum integrals are defined as
\begin{align}
 I_0=\int_{\mathbf k}\frac{1}{D},\qquad
 I_1=\int_{\mathbf k}\frac{k^2x^2}{\omega_k^2D},\qquad
 I_2=\int_{\mathbf k}
       \frac{\omega_k^2+v^2k^2x^2}{\omega_k^2D^2},
 \label{eq:soft-integrals}
\end{align}
with $D\equiv\omega_k^2-v^2k^2x^2=m_\sigma^2+(1-v^2x^2)k^2$. The integrand of \(I_2\) scales as \(\lambda^{-4}\), so \(I_2\sim m_\sigma^{-1}\). Hence \(m_\sigma^2 I_2\) is linear in \(m_\sigma\) at leading
order. It contributes at the same order as the mass-dependent parts
of \(I_0\) and \(I_1\). Evaluating these integrals as shown in
Appendix~\ref{app:soft}, we obtain
\begin{align}
I_0&=
\frac{\Lambda}{2\pi^2}
\frac{\operatorname{artanh}v}{v}
-\frac{m_\sigma}{4\pi s}
+O\!\left(\frac{m_\sigma^2}{\Lambda}\right),
\nonumber\\
I_1&=
\frac{\Lambda}{2\pi^2v^2}
\left(\frac{\operatorname{artanh}v}{v}-1\right)
-\frac{m_\sigma}{4\pi s(1+s)}
+O\!\left(\frac{m_\sigma^2}{\Lambda}\right),
\nonumber\\
I_2&=
\frac{1}{4\pi m_\sigma\,s(1+s)}
+O\!\left(\frac{1}{\Lambda}\right),
 \label{eq:soft-integrals-expanded}
\end{align}
with $v=\frac{|\mathbf q|}{E_q}$, $s=\sqrt{1-v^2}=\frac{M}{E_q}$. The expressions at $v=0$ are understood by continuity. Retaining only the leading cutoff independent terms, which are linear in $m_\sigma$, gives
\begin{align}
 A_{\sigma,\mathrm{IR}}
 &=\frac{g_s^2m_\sigma}{16\pi M}
 \left[\frac{(2M+3E_q)T}{E_q+M}+2E_qF_q\right],\nonumber\\
 B_{\sigma,\mathrm{IR}}
 &=\frac{g_s^2m_\sigma}{16\pi M}
 \left[\frac{3T}{E_q+M}+2F_q\right],\nonumber\\
 C_{\sigma,\partial,\mathrm{IR}}
 &=\frac{g_s^2m_\sigma}{16\pi}
 \left[\frac{T}{(E_q+M)^2}+\frac{2F_q}{M}\right].
 \label{ABC_soft}
\end{align}
For each coefficient, we subtract its value at \(m_\sigma=0\)
while keeping \(\Lambda\) fixed. The terms proportional to \(\Lambda\)
cancel in this difference. Equation~\eqref{ABC_soft} gives the leading
term, which is linear in \(m_\sigma\).
Substituting into \eqref{eq:current-decompose}, we obtain 
\begin{align}
\delta J_{5,\mathrm{crit}}^\mu
&=
\mathcal K_q
\epsilon^{\mu\nu\alpha\lambda}
q_{\perp,\nu}u_\alpha
\left(\partial_{\lambda}m_\sigma\right),
\label{critical_current}
\end{align}
with
\begin{align}
\mathcal K_q=\frac{\hbar g_s^2 T}{32\pi M E_q^3}G(E_q,\mathbf q),\qquad
G(E_q,\mathbf q)=\Big(1+\frac{\Eq^2}{2(\Eq+M)^2}\Big)f_q-\frac{M\Eq}{\Eq+M}\,f'_q .
\label{critical_coefficient}
\end{align}
The current is orthogonal to \(u^\mu\), \(\bar q^\mu\), and \(\partial^\mu m_\sigma\). In the local rest frame, its spatial part is proportional to \(\vq\times\bm\nabla m_\sigma\). A spatially homogeneous change in \(\xi\) therefore produces no current from this source.

The retained infrared self-energy coefficients are proportional to \(m_\sigma\), so their spacetime derivatives contain both terms proportional to \(\partial_\beta m_\sigma\) and terms proportional to \(m_\sigma\) multiplying derivatives of the remaining local quantities. Equation \eqref{critical_current} retains the former. The latter include contributions involving gradients of the temperature, chemical potential, and fluid velocity, as well as derivatives of the distribution factors. Provided that these remaining factors and their gradients stay bounded in the critical limit, such terms vanish as \(m_\sigma\to0\), whereas the thermodynamic derivatives of \(m_\sigma\) can become singular. They are therefore subleading in the critical scaling analysis of the selected source. 

\section{Critical contribution to quark spin polarization}
\label{sec:scaling}
Near the QCD critical end point, we assume the equilibrium static scaling of the three dimensional Ising universality class \cite{ParottoEtAl:2018Ising}. Let \(r\) and \(h\) denote the dimensionless temperature-like and magnetic-field-like variables. The latter is the field conjugate to the Ising order parameter. Using the scaling form of the Ising correlation length~\cite{EngelsEtAl:2003Scaling}, we can express \(\xi\) in two equivalent ways,
\begin{align}
 \xi&=\xi_0|r|^{-\nu} f_\xi(z),&
 z&=\frac{h}{|r|^{\beta\delta}}, \nonumber\\
 \xi&=\xi_0|h|^{-\nu/(\beta\delta)}\widetilde f_\xi(w),&
 w&=\frac{r}{|h|^{1/(\beta\delta)}} .
 \label{eq:xi-rh}
\end{align}
The scaling variables and functions in Eq.~\eqref{eq:xi-rh} are dimensionless.
The microscopic length \(\xi_0\) sets the absolute scale of \(\xi\).
Differentiating \(\mS=\xi^{-1}\) with respect to each scaling variable while holding the other fixed gives
\begin{align}
 D_r&\equiv\frac{\partial\mS}{\partial r}\Big|_h=
 \frac{\sgn(r)}{\xi_0}
   \Big(\frac{\xi}{\xi_0}\Big)^{1/\nu-1}
   f_\xi(z)^{-1/\nu}
   \Big[\nu+\beta\delta\,z\frac{f_\xi'(z)}{f_\xi(z)}\Big],\nonumber\\
 D_h&\equiv\frac{\partial\mS}{\partial h}\Big|_r=\frac{\sgn(h)}{\beta\delta\,\xi_0}
   \Big(\frac{\xi}{\xi_0}\Big)^{\beta\delta/\nu-1}
   \widetilde f_\xi(w)^{-\beta\delta/\nu}
   \Big[\nu+w\frac{\widetilde f_\xi'(w)}{\widetilde f_\xi(w)}\Big].
   \label{eq:DrDh}
\end{align}
Both derivatives carry dimensions of energy. On the corresponding
axes, their scaling functions reduce to constants,
\begin{align}
 D_r^{h=0}&=\frac{C_r}{\xi_0}\Big(\frac{\xi}{\xi_0}\Big)^{1/\nu-1},\qquad \qquad 
  D_h^{r=0}=\frac{C_h}{\xi_0}\Big(\frac{\xi}{\xi_0}\Big)^{\beta\delta/\nu-1},
 \label{eq:Drh-axis}
\end{align}
where $C_r=\nu\,\sgn(r)\,f_\xi(0)^{-1/\nu}$ and $C_h=\frac{\nu\,\sgn(h)}{\beta\delta}\widetilde f_\xi(0)^{-\beta\delta/\nu}$. Taking the 3d Ising critical exponents \(\nu=0.630\), \(\beta=0.326\), and \(\delta=4.80\), we find
\begin{equation}
 |D_r^{h=0}|\propto \xi^{0.59},\qquad
 |D_h^{r=0}|\propto \xi^{1.48}.
 \label{eq:powers}
\end{equation}
The magnetic-field-like derivative is more singular in its own axis limit. The two powers refer to different axes. At a general point the scaling functions and their derivatives must be evaluated there. 

The map between QCD thermodynamic variables and the Ising variables is nonuniversal~\cite{ParottoEtAl:2018Ising}.
We use the dimensionless variables \(\tau=(T-T_c)/T_c\) and \(\alpha_B-\alpha_{B,c}=\mu_B/T-\mu_{B,c}/T_c\).
To linear order near the CEP, we write
\begin{equation}
 \begin{pmatrix}r\\ h\end{pmatrix}
 =
 \begin{pmatrix}r_\tau&r_\alpha\\ h_\tau&h_\alpha\end{pmatrix}
 \begin{pmatrix}\tau\\ \alpha_B-\alpha_{B,c}\end{pmatrix},
 \label{eq:map}
\end{equation}
with $r_\tau h_\alpha-r_\alpha h_\tau\ne0$. 
We write the mass gradient as
\(\partial_\lambda m_\sigma=D_r\,\partial_\lambda r+D_h\,\partial_\lambda h\).
Using Eqs.~\eqref{critical_current} and \eqref{eq:map}, we obtain our main result for the critical contribution to the axial current,
\begin{equation}
\begin{gathered}
 \delta J^\mu_{5,\mathrm{crit}}
 =\epsilon^{\mu\nu\alpha\lambda}q_{\perp,\nu}u_\alpha
 \bigl(\chi_T\,\partial_\lambda T+\chi_\mu\,\partial_\lambda\alpha_B\bigr),\\[3pt]
 \chi_T=\frac{\mathcal K_q}{T_c}(r_\tau D_r+h_\tau D_h),\qquad
 \chi_\mu=\mathcal K_q(r_\alpha D_r+h_\alpha D_h).
 \end{gathered}
 \label{eq:coefficients}
\end{equation}
Here \(\mathcal K_q\) is given in Eq.~\eqref{critical_coefficient} and \(D_r\) and \(D_h\) in Eq.~\eqref{eq:DrDh}.
The coefficient \(\chi_T\) describes the response to a temperature gradient at fixed \(\alpha_B\).
The spin Hall coefficient \(\chi_\mu\) describes the response to a gradient of \(\alpha_B\) at fixed \(T\).
Both responses can probe the more singular derivative \(D_h\) if \(h_\tau\) and \(h_\alpha\) are nonzero.

In particular, $\partial_\lambda\alpha_B=\frac{1}{T}\partial_\lambda\mu_B-\frac{\mu_B}{T^2}\partial_\lambda T$. The term proportional to \(\partial_\lambda T\) in this identity is part of the chemical driving force. In hydrodynamic decompositions of the spin polarization, temperature gradients also enter the thermal vorticity and the term involving the fluid acceleration~\cite{YiEtAl:2021Local,Fang:2023bbw}. Here we vary the scalar mass at fixed flow. This determines the temperature gradient coefficient in Eq.~\eqref{eq:coefficients} but leaves the full response to velocity gradients undetermined.

In the thermodynamic limit, the equilibrium correlation length diverges at the CEP. The infrared contribution to the quark self-energy then vanishes as \(\xi^{-1}\), yet its thermodynamic derivatives can diverge. For example, Eqs.~\eqref{eq:powers} and \eqref{eq:coefficients} show that along \(r=0\) the contribution \(\mathcal K_q h_\alpha D_h\) to the spin Hall coefficient \(\chi_\mu\) grows in magnitude as \(\xi^{1.48}\) if \(\mathcal K_q h_\alpha\) remains finite and nonzero. However, in a heavy ion collision, the size of the region near the CEP limits the spatial extent of critical correlations \cite{StephanovRajagopalShuryak:1999Freezeout}. The finite time spent in this region can impose an even stronger constraint. As \(\xi\) grows, long wavelength fluctuations take longer to equilibrate. This critical slowing down can prevent \(\xi\) from reaching its equilibrium value as the fireball expands and cools \cite{BerdnikovRajagopal:2000Slowing,RajagopalEtAl:2020HydroPlus}. For trajectories passing close to the CEP, the freeze-out correlation length is estimated to be about \(3\,\mathrm{fm}\) \cite{BerdnikovRajagopal:2000Slowing}, with the precise value depending on the cooling history and the relaxation rate.

However, even a modest increase in \(\xi\) can appreciably enhance the response. Within the scaling regime, doubling \(\xi\) increases \(|D_r|\) along \(h=0\) by a factor of about \(1.5\) and \(|D_h|\) along \(r=0\) by a factor of about \(2.8\). In the following, we use finite values of \(\xi\) in the equilibrium scaling relations to estimate how large the two critical contributions can be relative to their local equilibrium counterparts. A prediction for a specific collision would require following the evolution of both the critical fluctuations and the thermodynamic gradients.

\section{Numerical estimates of the two gradient responses}
\label{sec:estimates}
\subsection{Local-equilibrium reference currents}
In the following, we estimate the relative magnitude of the above critical effects to the local equilibrium spin polarization vector.  We start from the distribution gradient term in the frame $n^\mu=u^\mu$ \cite{Hattori:2019ahi,Yang:2020hri}.
\begin{equation}
 \mathcal{A}_{\text{leq}}^{<,\mu}
 =2\pi\hbar\,\delta(q^2-M^2)
 \frac{\epsilon^{\mu\nu\alpha\beta}q_\alpha u_\beta}{2(q\cdot u+M)}
 \partial_{X,\nu}f_{\text{leq}},\qquad
 f_{\text{leq}}=\frac{1}{\exp(q\cdot u/T-\alpha_s)+1},
 \label{eq:leq-wigner}
\end{equation}
where we have dropped the dynamical contribution $a^\mu f_A$, the pseudoscalar collision term $C_P[f_V]$, and the background electromagnetic field contribution. To compare with the above derived critical enhanced current \eqref{eq:coefficients}, we keep only the derivative on the temperature and $\mu/T$. With
\(f_q=f_{\text{leq}}\on\), the same integral on the positive energy branch as in Eq.~\eqref{eq:current-int}
yields
\begin{equation}
 J^\mu_{5,\text{leq}}\big|_{\partial T,\partial\alpha_s}=
 \frac{\hbar f_q(1-f_q)}{4(\Eq+M)T^2}\epsilon^{\mu\nu\alpha\lambda}q_\nu u_\alpha \partial_\lambda T
 +\frac{\hbar f_q(1-f_q)}{4\Eq(\Eq+M)}\epsilon^{\mu\nu\alpha\lambda}q_\nu u_\alpha \partial_\lambda \Big(\frac{\mu_s}{T}\Big).
 \label{eq:leq}
\end{equation}
The first coefficient provides the temperature gradient reference to be compared with the critical enhanced counterpart \eqref{eq:coefficients}. A comparison with the full thermal vorticity current such as in Ref.~\cite{Fang:2023bbw} would require a consistent treatment of the velocity gradients.

For a strange quark, \(\mu_s=\mu_B/3-\mu_Q/3-\mu_S\), where \(\mu_Q\) and \(\mu_S\) are the electric charge and strangeness chemical potentials. We parametrize the component along the baryon gradient by \(\partial_\lambda\alpha_s=\kappa_s\partial_\lambda\alpha_B\). Taking \(\kappa_s=1/3\) amounts to neglecting gradients of \(\mu_Q/T\) and \(\mu_S/T\). In the conventional baryonic SHE, the explicit baryon charge changes sign between a quark and its antiquark~\cite{Fu:2022myl}.
The opposite signs of the SHE contributions for \(\Lambda\) and \(\bar\Lambda\) also follow from the Kubo analysis in Ref.~\cite{Buzzegoli:2025Kubo}. However, the critical mass gradient is a property of the medium. Its coefficient in Eq.~\eqref{eq:coefficients} contains no explicit probe charge. We still use the term ``SHE channel'' because the critical and conventional contributions are both driven by \(\partial_\lambda(\mu_B/T)\). But the critical contribution does not change sign between \(s\) and \(\bar s\).

We compare in the following $\delta J^\mu_{5,\mathrm{crit}}$ \eqref{eq:coefficients} against the equilibrium temperature gradient and chemical potential gradient contribution $J^\mu_{5,\text{leq}}\big|_{\partial T,\partial\alpha_s}$ in \eqref{eq:leq}. We define the corresponding ratios by comparing the coefficients multiplying the same
tensor in Eqs.~\eqref{eq:coefficients} and \eqref{eq:leq}. For each $r$ and $h$, we evaluate \(D_{r,h}\) on its own axis, namely \(D_r^{h=0}\) and \(D_h^{r=0}\). For the polarization driven by temperature gradient $\epsilon^{\mu\nu\alpha\lambda} q_{\perp,\nu}u_\alpha\partial_{\lambda}T$, the ratios between critical enhanced effect and the conventional effect along temperature-like axis and magnetic-field-like axis are
\begin{align}
 R_{rT}
 &=\frac{\gs^2 T^3(\Eq+M)}{8\pi M\Eq^3 T_c}
   \frac{G_q}{f_q(1-f_q)}\,\big|r_\tau D_r^{h=0}\big|,\nonumber\\
R_{hT}
 &=\frac{\gs^2 T^3(\Eq+M)}{8\pi M\Eq^3 T_c}
   \frac{G_q}{f_q(1-f_q)}\,\big|h_\tau D_h^{r=0}\big|,
 \label{eq:RT}
\end{align}
For the polarization driven by chemical potential gradient $\epsilon^{\mu\nu\alpha\lambda} q_{\perp,\nu}u_\alpha\partial_{\lambda}(\mu_B/T)$,  the ratios between critical enhanced effect and the conventional effect along temperature-like axis and magnetic-field-like axis are
\begin{align}
R_{r\mu}&=\frac{\gs^2 T(\Eq+M)}{8\pi M\Eq^2|\kappa_s|}
   \frac{G_q}{f_q(1-f_q)}\,\big|r_\alpha D_r^{h=0}\big|,\nonumber\\
R_{h\mu}&=\frac{\gs^2 T(\Eq+M)}{8\pi M\Eq^2|\kappa_s|}
   \frac{G_q}{f_q(1-f_q)}\,\big|h_\alpha D_h^{r=0}\big|,
 \label{eq:Rmu}
\end{align}
with $G_q$ given by \eqref{critical_coefficient}. For a given Ising direction $i=h$ or $r$, the ratio between the two relative corrections is
\begin{equation}
 \frac{R_{i\mu}}{R_{iT}}
 =\frac{E_qT_c}{|\kappa_s|T^2}
 \left|\frac{i_\alpha}{i_\tau}\right|.
 \label{eq:ratio}
\end{equation}
The dependence on the coupling constant, the correlation
length, and the critical exponent cancels in this ratio.
For $T\simeq T_c$, $\kappa_s=1/3$, and comparable mapping
coefficients $|i_\alpha|\simeq|i_\tau|$, this ratio reduces
to approximately $3E_q/T$.
The critical correction can therefore be considerably
larger relative to the conventional SHE contribution than
to the temperature gradient contribution, even though
both corrections exhibit the same critical scaling.
\subsection{Benchmark parameters and momentum dependence}

Following the strange quark memory scenario of Ref.~\cite{Fu:2022myl}, we consider a strange quark with mass $M=0.30\,\mathrm{GeV}$ and baryon charge $\kappa_s=1/3$. To investigate the momentum dependence of the critical enhancement, we consider three representative momenta $|\bm q|=0.5,\,1.0$, and $2.0\,\mathrm{GeV}$ in the local rest frame of the fluid. We choose \(\gs=1\) to illustrate the effect of a small strange component in the critical mode. Ref. \cite{Schaefer:2008hk} obtains \(g\simeq6.5\) from the vacuum constituent mass of the light quarks in their three flavor quark-meson model. Using this value in our projection \(\gs=(g/\sqrt{2})\sin\theta_s\), we find \(|\sin\theta_s|\simeq0.22\) for our benchmark. Varying the mixing angle gives the range \(0\leq|\gs|\leq g/\sqrt{2}\simeq4.6\) for this choice of \(g\). This range reflects only the normalization of the scalar mode. The mixing angle at the CEP remains undetermined. At fixed values of the other parameters, all four ratios in Eqs.~\eqref{eq:RT} and \eqref{eq:Rmu} scale as \(\gs^2\). We take $T=T_c=0.15\,\mathrm{GeV}$ and $\mu_s=0$, so that the dependence on the correlation length enters only through the thermodynamic derivatives of $m_\sigma$. Here $\mu_s=0$ specifies the local value of the chemical potential in the distribution function and does not require its spatial gradient to vanish.

For the critical scaling, we take the microscopic correlation length to be $\xi_0=0.5\,\mathrm{fm}$ and vary $\xi$ from $1.5$ to $5\,\mathrm{fm}$. This range covers the correlation lengths discussed above and extends to somewhat larger values to illustrate the sensitivity of the spin response to the growth of critical fluctuations.
We use $\hbar c=0.197327\,\mathrm{GeV\,fm}$ to convert lengths into natural units. With the three dimensional Ising critical exponents $\nu=0.630$, $\beta=0.326$, and $\delta=4.80$, and the normalization $f_\xi(0)=\widetilde f_\xi(0)=1$, the amplitudes in Eq.~\eqref{eq:Drh-axis} become $|C_r|=\nu\simeq0.63$ and $|C_h|=\nu/(\beta\delta)\simeq0.40$. We evaluate the two contributions separately along the temperature-like axis ($h=0$) and the magnetic-field-like axis ($r=0$).

\begin{figure}[H]
\centering
\includegraphics[height=0.258\textwidth]{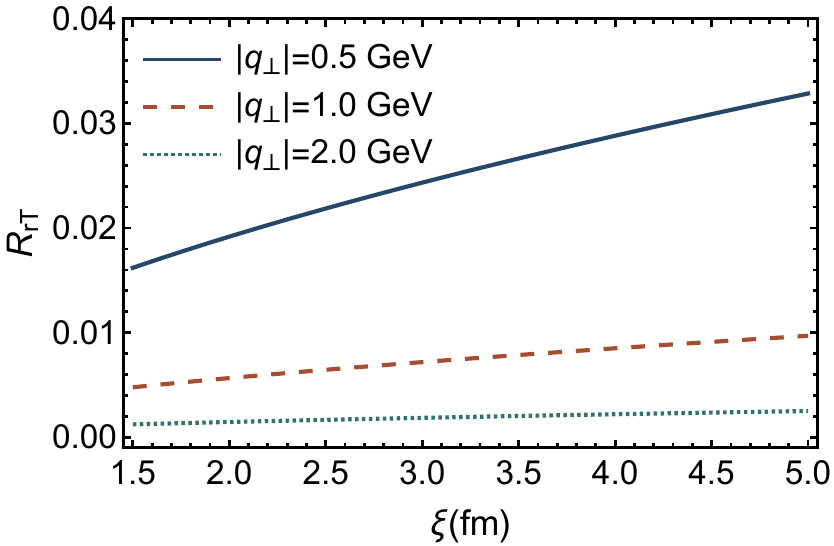}
\includegraphics[height=0.25\textwidth]{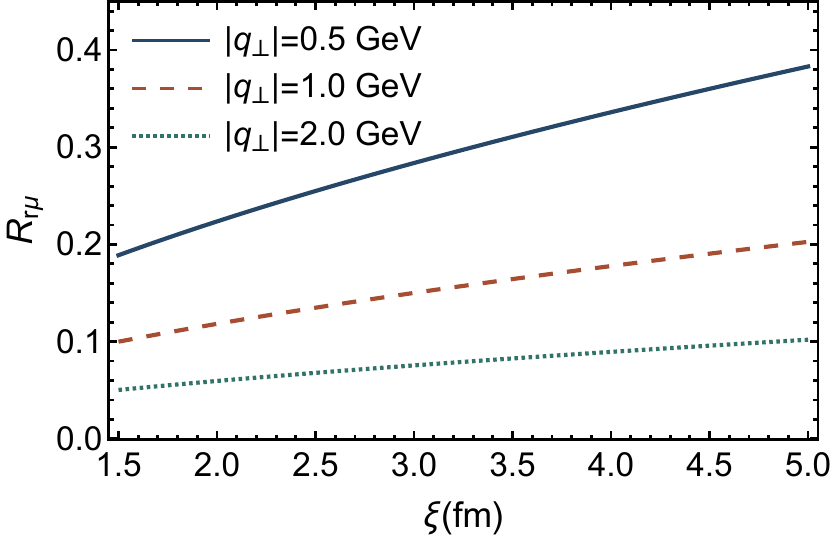}
\includegraphics[height=0.25\textwidth]{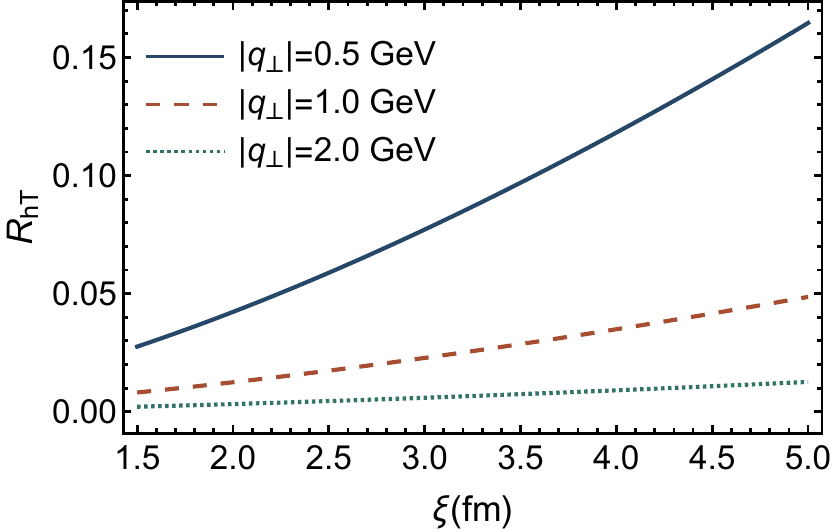}
\includegraphics[height=0.25\textwidth]{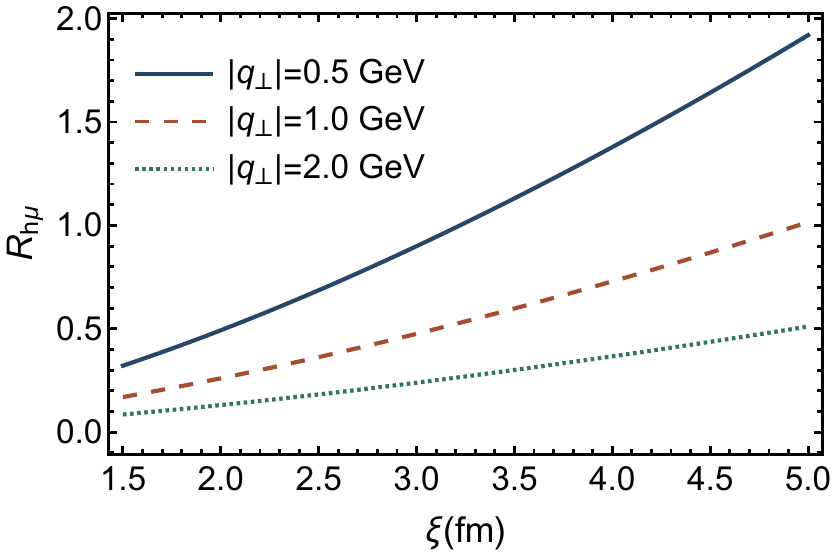}
\caption{Magnitude of the critical contribution relative to the local-equilibrium response to \(\bm\nabla T\) (left) and \(\bm\nabla(\mu_B/T)\) (right). The upper row uses \(D_r^{h=0}\) and the lower row uses \(D_h^{r=0}\).  Only the right column refers to the SHE. The left column uses the temperature gradient part of Eq.~\eqref{eq:leq} as its reference.}
\label{fig1}
\end{figure}

The mapping between the QCD thermodynamic variables and
the Ising scaling variables is nonuniversal.
For an illustrative estimate, we choose
$r_\tau=r_\alpha=h_\tau=1$ and $h_\alpha=-1$
in Eq.~\eqref{eq:map}.
With this choice, the two Ising gradients are given by $\bm\nabla r =\frac{\bm\nabla T}{T_c}+\bm\nabla\alpha_B$ and $\bm\nabla h =\frac{\bm\nabla T}{T_c}-\bm\nabla\alpha_B$. This choice gives equal weight to the two dimensionless gradients in each Ising direction.
Figure~\ref{fig1} compares the responses to these gradients separately.
For example, at fixed temperature and momentum, Eq.~\eqref{eq:Rmu} gives
\(R_{h\mu}\propto |h_\alpha|\,\xi^{1.48}\) along \(r=0\).
The map sets the weight of this contribution, while Ising scaling fixes the power of \(\xi\).
The relative directions of the two gradients enter when we combine the responses to obtain the local current in Eq.~\eqref{eq:coefficients}.

The left panels of Fig.~\ref{fig1} show the temperature gradient response and the right panels show the SHE response, each normalized to its local equilibrium value. All four ratios increase with the correlation length, reflecting the growing sensitivity of the sigma screening mass to thermodynamic variations near the CEP. The increase is relatively mild in the temperature-like direction, where \(R_{rT}\) and \(R_{r\mu}\) scale as \(\xi^{(1-\nu)/\nu}\simeq\xi^{0.59}\). In contrast, the magnetic-field-like contributions scale as \(\xi^{\beta\delta/\nu-1}\simeq\xi^{1.5}\), producing a substantially steeper rise. Therefore increasing \(\xi\) from \(1.5\) to \(5\,\fm\) multiplies the
temperature-like ratios by \(2.03\) and the magnetic-field-like ratios by \(5.97\).

The relative correction is larger in the SHE channel than for the temperature gradient contribution. For the chosen mapping and \(T=T_c\), Eq.~\eqref{eq:ratio} reduces to \(3\Eq/T\), which is about \(11.7\)
at \(p=0.5\,\GeV\). Thus, for the benchmark parameters, the critical contribution remains a moderate correction to the conventional temperature gradient response, while it can become comparable to or exceed the conventional SHE channel. 

All four panels exhibit a pronounced momentum dependence, with the largest ratios occurring at the lowest momentum shown. For example, at \(\xi=5\) fm, \(R_{h\mu}\) decreases from approximately \(1.9\) at \(|\mathbf q_\perp|=0.5\) GeV to \(0.5\) at \(2.0\) GeV. The temperature gradient ratios decrease even more rapidly with momentum. This behavior follows from the energy dependent prefactors in Eqs. \eqref{eq:coefficients}.

These results indicate that the critical self-energy mechanism may appreciably modify the local spin Hall response, particularly at lower momenta when the magnetic-field-like critical sensitivity is relevant. The numerical magnitudes should nevertheless be interpreted as illustrative estimates within the strange quark memory scenario. They depend quadratically on the effective coupling \(g_{s\sigma_{\mathrm{crit}}}\), as well as on the QCD-Ising mapping coefficients and the correlation length. Moreover, the plotted ratios compare local axial-current contributions rather than the final measured \(\Lambda\) polarization. Quantifying the observable signal requires incorporating the spacetime evolution, the geometry of the thermodynamic gradients, and the conversion of quark spin polarization into hadronic polarization.

The ratios in Figure.\ref{fig1} compare the magnitudes of individual local axial-current contributions. A ratio of order unity indicates that the selected critical source is comparable in magnitude to the corresponding conventional source under the assumed conditions. Moreover, because the ratios are defined using absolute values, they do not determine whether the critical contribution reinforces or opposes the reference contribution. That comparison requires the signed response coefficients and the geometry of the thermodynamic gradients. The critical enhancement discussed here therefore refers to the growth of the response magnitude, rather than necessarily to an increase in the net polarization. Connecting this local response to a measured \(\Lambda\) polarization requires specifying the spacetime evolution and freeze-out prescription, the transfer of strange  quark spin to the hyperon, and the momentum integration relevant to the measurement.  The present estimates identify a potentially appreciable microscopic contribution; they do not yet provide a quantitative prediction for the final \(\Lambda\) polarization.

\section{Summary and outlook}
\label{sec:outlook}

In this work, we have studied the effect of critical fluctuations on quark spin polarization near the QCD critical end point. Within the framework of quantum kinetic theory, we focus on the spin polarization induced by the spacetime gradient of the real part of the quark vector self-energy. We calculate the one-loop self-energy arising from the coupling between quarks and soft sigma fluctuations in the quark-meson model.

We find that the leading infrared contribution to the quark self-energy is proportional to the sigma screening mass $m_\sigma=\xi^{-1}$. This contribution vanishes as the system approaches the CEP. However, its thermodynamic derivatives can diverge due to the growing sensitivity of $m_\sigma$ to thermodynamic variations. This provides a microscopic mechanism for the critical enhancement of quark spin polarization induced by thermodynamic gradients.

Using the static scaling relations of the three dimensional Ising universality class, we find that the corresponding derivatives of $m_\sigma$ scale as $\xi^{0.59}$ and $\xi^{1.48}$ along the temperature-like and magnetic-field-like axes, respectively. Through the mapping between the QCD and Ising variables, both critical contributions can enter the spin response to the temperature gradient and the gradient of $\mu_B/T$.

Our numerical estimates suggest that the critical correction can be particularly important for the spin Hall effect at low quark momenta. For the benchmark parameters considered in this work, the magnetic-field-like contribution can become comparable to the conventional spin Hall contribution even at a finite correlation length. The magnitude of this effect depends on the coupling between quarks and the critical mode, the QCD-Ising mapping, and the correlation length.

Several aspects deserve further investigation. A quantitative study of hyperon polarization in heavy ion collisions requires incorporating the critical contribution into realistic hydrodynamic simulations. The dynamical evolution of critical fluctuations is also important, since critical slowing down limits the growth of the correlation length.

Another interesting direction is to study spin correlations near the QCD critical end point. As the correlation length increases, quarks at different spacetime points can be affected by the same critical fluctuations. This may generate spin correlations even when the average spin polarization is small. Hyperon spin correlations provide a possible probe of correlations between the constituent spins~\cite{ShengEtAl:2026Hyperon}.
Quark-antiquark spin correlations near the CEP are of particular interest~\cite{ChenEtAl:2025CriticalSpin}.
Anisotropic correlations between strange quarks and antiquarks can contribute to the spin alignment of \(\phi\) mesons through quark coalescence~\cite{ShengEtAl:2023Alignment,ShengEtAl:2024Dynamics}. How these spin correlations scale with the correlation length and whether they provide a more sensitive probe of the QCD critical end point will be presented elsewhere. 

\acknowledgments
The author would like to thank Shi Pu and Cong Yi for fruitful discussion.

\appendix
\section{Soft-momentum expansion of the quark self-energy}
\label{app:soft}

\emph{On-shell projections.}
We write \(\varepsilon=E_{\mathbf q-\mathbf k}\) and label the poles by
\(\eta=\pm1\). At \(q_0=E_q\), Eq.~\eqref{eq:pole-pairs} gives
\(P_+/(2\omega_k)\simeq-1/D\), whereas \(P_-/(2\omega_k)\) tends to
\(1/(4E_q^2)\). Only the positive-energy quark pole contributes at the
order retained. It gives \(-g_s^2F_q I_0/2\) in both \(A_\sigma\) and
\(E_qB_\sigma\).

For the scalar poles, \(R_\eta/(2\varepsilon)=1/U_\eta\) on shell, with
\(U_\eta=(E_q-\eta\omega_k)^2-\varepsilon^2
=m_\sigma^2-2E_q(\eta\omega_k-vkx)\).
Since \(N_B/(2\omega_k)\simeq T/(2\omega_k^2)\), we need
\begin{equation}
 \frac{1}{U_\eta}
 =-\frac{1}{2E_q(\eta\omega_k-vkx)}
  -\frac{m_\sigma^2}{4E_q^2(\eta\omega_k-vkx)^2}+O(\lambda).
 \label{eq:app-Uexp}
\end{equation}
For both \(A_\sigma\) and \(E_qB_\sigma\), the leading term in the pole
sum is \(-vkx/D\). It is odd in \(x\) and integrates to zero.
The even parts are
\begin{equation}
 \left[\sum_{\eta=\pm1}\frac{1}{U_\eta}
 \begin{pmatrix}E_q-\eta\omega_k\\ E_q-kx/v\end{pmatrix}\right]_{\rm even}
 =\frac{1}{E_qD}\begin{pmatrix}\omega_k^2\\ k^2x^2\end{pmatrix}
 -\frac{m_\sigma^2(\omega_k^2+v^2k^2x^2)}{2E_qD^2}
 \begin{pmatrix}1\\1\end{pmatrix}+O(\lambda).
 \label{eq:app-even}
\end{equation}
Multiplying by \(-g_s^2T/(2\omega_k^2)\), integrating over \(\mathbf k\),
and adding the quark pole gives the first two lines of Eq.~\eqref{eq:she-ir-ABC}.

\emph{Energy derivative.}
In Eq.~\eqref{eq:she-ir-projections} we differentiate at fixed \(\mathbf q\)
before setting \(q_0=E_q\). For the quark pole,
\(\varepsilon-E_q+kx/v\simeq(1-v^2)kx/v\). Omitting the common factor
\(g_s^2\), we obtain
\begin{equation}
 \frac{F_+}{2\varepsilon}
 \left[\partial_{q_0}
 \frac{\varepsilon-E_q+kx/v}{(q_0-\varepsilon)^2-\omega_k^2}
 \right]_{q_0=E_q}
 \simeq-\frac{F_q(1-v^2)k^2x^2}{E_qD^2}
 =-\frac{F_q}{2E_q}\frac{1-v^2}{v}\,\partial_v\frac{1}{D}.
 \label{eq:app-Cquark}
\end{equation}
For each scalar pole, the derivative acts on both the numerator and
the denominator. The result obeys the identity
\begin{equation}
 \left[\partial_{q_0}
 \frac{q_0-\eta\omega_k-E_q+kx/v}{(q_0-\eta\omega_k)^2-\varepsilon^2}
 \right]_{q_0=E_q}
 =\frac{1}{U_\eta}
 -\frac{2(E_q-\eta\omega_k)(kx/v-\eta\omega_k)}{U_\eta^2}
 =\frac{d}{dE_q}\frac{E_q-\eta\omega_k}{U_\eta}.
 \label{eq:app-Cscalar}
\end{equation}
Only the last derivative is taken along the mass shell at fixed \(M\),
\(k\), \(x\), and \(m_\sigma\). Indeed, \(d(E_qv)/dE_q=1/v\), so
\(dU_\eta/dE_q=2(kx/v-\eta\omega_k)\). Since \(N_B/(2\omega_k)\)
is independent of \(E_q\), we can differentiate the scalar contribution
to \(A_\sigma\) directly. Using \(dv/dE_q=(1-v^2)/(vE_q)\), we find
\begin{equation}
 \left.C_{\sigma,\partial}^{\rm soft}\right|_{\rm scalar}
 \simeq-\frac{g_s^2T}{4}\frac{d}{dE_q}
 \left(\frac{2I_0-m_\sigma^2 I_2}{E_q}\right)
 =\frac{g_s^2T}{4E_q^2}
 \left(1-\frac{1-v^2}{v}\partial_v\right)(2I_0-m_\sigma^2 I_2).
 \label{eq:app-CfromA}
\end{equation}
Adding the quark contribution from Eq.~\eqref{eq:app-Cquark} gives
the last line of Eq.~\eqref{eq:she-ir-ABC}.

\emph{Infrared integrals.}
We subtract \(I_0(0,v)=\Lambda\,\operatorname{artanh}v/(2\pi^2v)\)
at fixed cutoff. The subtracted radial integral contains
\(m_\sigma^2\int_0^\Lambda dk/D\), which is linear in \(m_\sigma\)
at leading order. Thus
\begin{equation}
 I_0(m_\sigma,v)-I_0(0,v)
 =-\frac{m_\sigma}{8\pi}\int_{-1}^1\frac{dx}{(1-v^2x^2)^{3/2}}
 +O(m_\sigma^2/\Lambda)
 =-\frac{m_\sigma}{4\pi s}+O(m_\sigma^2/\Lambda).
 \label{eq:app-I0}
\end{equation}
The identity \(v^2k^2x^2=\omega_k^2-D\) gives
\(v^2 I_1=I_0(m_\sigma,v)-I_0(m_\sigma,0)\).
For \(I_2\), we use \(\partial_x(x/D)=(\omega_k^2+v^2k^2x^2)/D^2\)
to perform the angular integral first. This yields
\begin{equation}
 m_\sigma^2 I_2
 =\frac{m_\sigma^2}{2\pi^2}
 \int_0^\Lambda\frac{k^2\,dk}{(k^2+m_\sigma^2)(s^2k^2+m_\sigma^2)}
 =\frac{m_\sigma}{4\pi s(1+s)}+O(m_\sigma^2/\Lambda).
 \label{eq:app-I2}
\end{equation}
These expressions give Eq.~\eqref{eq:soft-integrals-expanded}.
Since \((1-v^2)\partial_v/v=-s\partial_s\), the operator in
Eq.~\eqref{eq:app-CfromA} annihilates the \(1/s\) term from \(I_0\).
Only \(m_\sigma^2 I_2\) supplies the linear scalar-pole term in
\(C_{\sigma,\partial}\). The limit \(v\to0\) is taken after angular integration.

\bibliographystyle{unsrt} 
\bibliography{ref1}

\end{document}